# Anomalous Thermal Brightening of Photoluminescence in Boron Arsenide

Gavin M. Latham[1,2], Ethan Thompson[1,2], Xiao Zhang[3], Mahammed S. Patel[4], Rajiv Premkumar[2], Henry Roberts[2], Moriah Weiss[5], Yulin Zhu[4], Aswin Kondusamy[4], Bing Lv[4], Emmanouil Kioupakis[3], and Xiuling Li[1,2,5,*]

[1] *Texas Materials Institute, The University of Texas at Austin, Austin, TX 78714, USA*

[2] *Microelectronics Research Center, Chandra Family Department of Electrical and Computer Engineering, The University of Texas at Austin, Austin, TX 78758, USA*

[3] *Department of Materials Science and Engineering, University of Michigan; Ann Arbor, Michigan 48109, USA*

[4] *Department of Physics, The University of Texas at Dallas; Richardson, 75080, USA*

[5] *Department of Chemistry, The University of Texas at Austin, Austin, TX 78712, USA*

*Corresponding author: Xiuling.li@utexas.edu

## Abstract

Cubic boron arsenide (BAs) is well known for its exceptionally high thermal conductivity, but its optical properties remain far less understood. We report temperature-dependent photoluminescence (PL) of bulk BAs crystals from 25 to 500 °C revealing a pronounced increase in emission intensity with temperature, opposite to the thermal quenching typical of most semiconductors. This thermal brightening, or negative thermal quenching, results from the temperature-enhanced phonon-assisted radiative rate in indirect-bandgap BAs, together with unusually weak defect-mediated nonradiative recombination. First-principles calculations identify LA and TO modes with appreciable electron–phonon coupling at the required energies consistent with the observed sideband separations; as phonon occupation increases with temperature, the resulting radiative enhancement outpaces the low nonradiative loss associated with the low density of deep-level defects. Power-dependent PL shows that four spectrally resolved band-edge features (P1-P4) scale linearly with excitation power, consistent with a common free-carrier origin. We assign P1/P2 and P3/P4 as Stokes and anti-Stokes phonon sideband transitions, respectively, coupled to ~30 meV LA($X \rightarrow \Gamma$) and ~75 meV TO($X \rightarrow \Gamma$) phonons, yielding a band gap of ~1.80 eV in agreement with reported values. Spatially- and passivation-dependent variability in the PL response, ranging from strong brightening to conventional dimming on the same crystal, shows that this behavior reflects a competition between phonon-assisted radiative and defect-driven non-radiative pathways rather than an intrinsic material constant. This work highlights the potential of BAs for high-temperature optoelectronics.

Cubic boron arsenide is a next generation III-V semiconducting material with promising electronic and thermal properties. Most notably, first-principles calculations predicted a thermal conductivity value of ~2000 $Wm^{-1}K^{-1}$ but has since been experimentally measured to be ~1300 $Wm^{-1}K^{-1}$ [1–4], due to a commonly found four-phonon scattering mechanism [3]. This puts it in line as one of the most thermally conductive bulk semiconductors, notably behind diamond’s 2200 $Wm^{-1}K^{-1}$ or isotope enriched cubic boron nitride's 1600 $Wm^{-1}K^{-1}$ [5]. Unlike diamond or boron nitride, cubic boron arsenide (hereafter as BAs) shows imminent promise with scalability, with early results using a flux growth technique and the Bridgman method [6,7]. Recently, BAs has also shown exotic thermal behavior with phonon focusing at room temperature [8]. Electrically, BAs exhibits desirable p-type semiconducting behavior with a hole mobility being predicted as $\mu_h = 2100\ cm^2V^{-1}s^{-1}$, electron mobility as $\mu_e = 1400\ cm^2V^{-1}s^{-1}$, and measured ambipolar mobilities of ~1600 $cm^2V^{-1}s^{-1}$ [9–11]. Because of these properties, it has garnered interest in high-performance electronics due to its ability to manage heat efficiently while also being a promising active material for high-speed electronics.

An application space that BAs has not seen much attention for is optoelectronics. Some work has been done to understand basic optical properties [12–15] but is often overshadowed by its thermal and electrical behavior. This article seeks to further the understanding of BAs’ practical high temperature optical behavior.

Photoluminescence spectroscopy (hereafter as PL) has been employed on BAs to study recombination mechanisms in its optical and phononic band structure. Prior PL studies have focused on low-temperature regimes ($T < 25$ °C)[16–18], leaving high-temperature recombination physics largely unexplored. High temperature PL ($T > 25$ °C) has seen infrequent usage in other material and device systems and is rarely used to study bulk materials due to thermal quenching behavior [19–22]. In this study, we report high temperature PL to measure bulk properties like the indirect bandgap energy, acoustical and optical phonon energies associated with momentum conservation in carrier recombination, as well as an observed anomalous negative thermal quenching. We confirm these results with first-principles calculations and construct a modified Arrhenius model to explain the apparent thermal brightening.

BAs samples were grown via the chemical vapor transport (CVT) method following a previously reported process [4,23,24]; the samples are observed to be degenerately doped p-type with the (111) plane acting as the primary crystal face. More details on the growth process can be found in the supplemental. Samples were cleaned in acetone, methanol, isopropyl alcohol, and water for 5 minutes each with light sonication. They were then dipped in 6:1 buffered oxide etch at room temperature for 10 minutes and semiconductor grade sulfuric acid at 50 °C for 10 minutes. To examine passivation effects on PL, some samples were coated with 10–20 nm of Al2O3 by ALD. After acid cleaning, samples were immediately loaded into a nitrogen-purged ALD chamber and pumped to vacuum to prevent oxidation, then coated at 230 °C.

PL measurements used a 532 nm excitation source passed through a 10 x 0.3 N objective, coupled to an iHR550 Horiba Scientific spectrometer with a Si CCD detector, collecting spectra from 2.2 eV (564 nm) to 1.2 eV (1033nm). Samples were held on a temperature-controlled stage (reported temperatures are stage temperatures) from 25–500 °C in 25 °C steps. Power dependence measurements modulate laser power from 0 μW to 1750 μW at 300 °C. Each power dependent spectrum collected is deconvoluted with a least squares method at the major peak locations. The area under the deconvoluted spectrum is plotted against power on a log – log scale. Because closely spaced Voigt fits depend heavily on initial conditions, they may not exactly reflect the material's physical response despite low residual error ($R^2 > 0.99$); further details on system-response correction, background subtraction, and deconvolution are in the supplemental. Optical micrographs taken after each PL measurement to monitor surface degradation are also included there.

Density functional theory [25,26] was employed to evaluate ground state properties of BAs using Quantum Espresso code [27,28]. The optimized norm-conserving Vanderbilt (ONCV) pseudopotential [29] is used along with the Perdew-Burke-Ernzerhof (PBE) [30] exchange-correlation functional, obtained from the PseudoDojo repository [31]. The wavefunctions are expanded as plane waves up to a cutoff energy of 80 Ry with a Brillouin zone sampling of 12 x 12 x 12 to ensure convergence of the total energy within 1 meV/atom. Phonon properties are evaluated using density functional perturbation theory [32] with a Brillouin zone sampling of 12 x 12 x 12. Subsequently, the EPW code [33] is utilized to obtain the electron-phonon matrix element [34] along the required path using the maximally localized Wannier function technique [35].

Figure 1 shows temperature-dependent PL spectra of an unpassivated BAs sample. A weak emission peak is observed near ~1.35 eV, which has been attributed to shallow carbon donor – acceptor pairs (C-DAP)[7,17]. A silicon donor-acceptor pair (Si-DAP) peak at ~1.6eV has been reported in literature at lower temperatures but is observed to be extinguished at temperatures near 25 °C [7] and is therefore not observed in our study. With increasing temperature, the C-DAP peak progressively quenches and vanishes near ~250 °C.

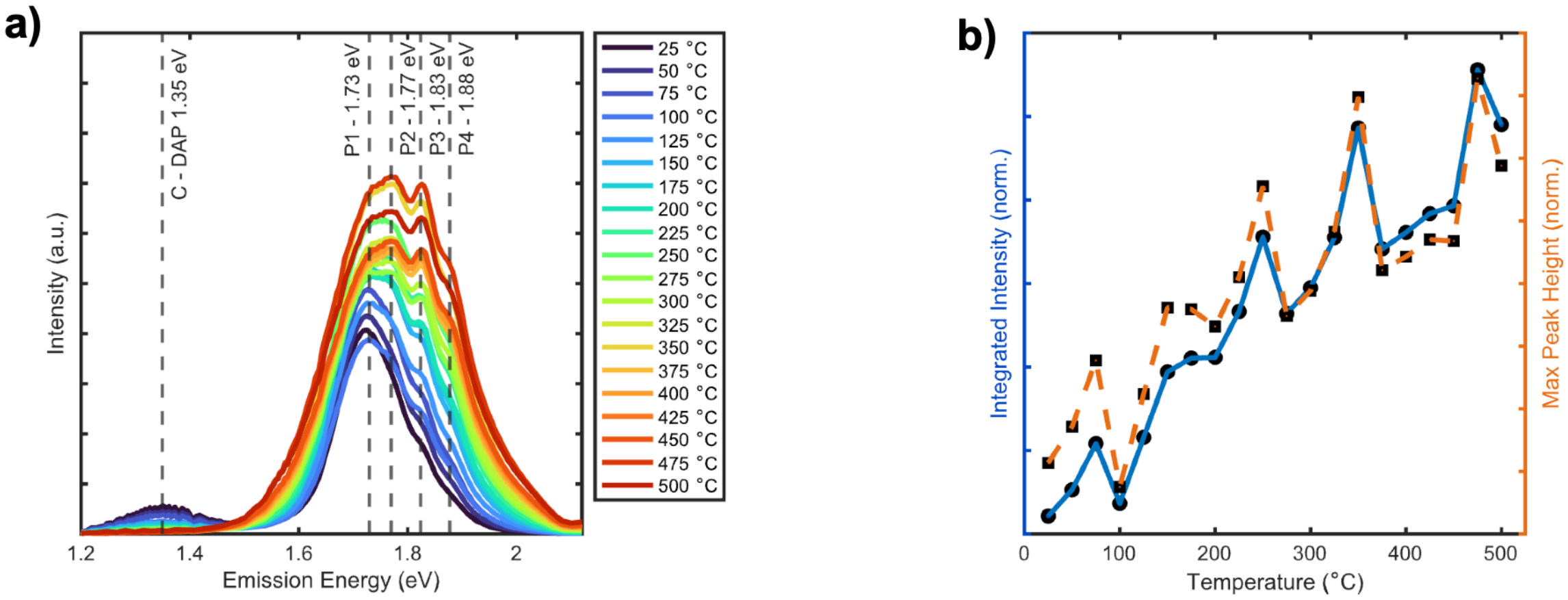

**Figure 1**: Temperature-dependent PL spectra of unpassivated BAs from room temperature to 500 °C. **(a)** A carbon donor-acceptor pair at 1.35 eV progressively quenches with temperature, while higher-energy peaks become dominant. Notably, the spectral set increases its intensity at higher temperatures, a sign of negative thermal quenching. **(b)** Integrated intensity of the spectral envelope plotted with the most intense peak’s intensity as a function of temperature. Both follow the same trend, indicating these peaks originate from a common source.

We first identify the various emission peaks above 1.7 eV. At room temperature, a previously reported [17] P1 peak at 1.73 eV dominates, with a shoulder at 1.83 eV (P3). At 125 °C, a previously reported P2 with energy 1.77 eV [9] becomes the most intense peak, while P3 strengthens and P4 begin to emerge at 1.88 eV. The spectra show that P1 and P2 are distinct emission features rather than a single peak shifting from 1.73 to 1.77 eV. P3 becomes more clearly resolved at 300 °C, and by 500 °C, all peaks have increased in intensity and P4 appears as a pronounced shoulder. All four peaks exhibit little peak shift with temperature, in contrast to the typical red shifting Varshni behavior which may be due to a compensating blue shift effect like the Burstein-Moss effect commonly found in highly doped materials. Their integrated and peak intensities track together, indicating a common origin for all four peaks.

To elucidate the origin of these peaks, a power dependence test was conducted as shown in Figure 2. It shows the spectral evolution at an elevated temperature, 300 °C, such that it can capture a response from P1, P2, P3, and P4.

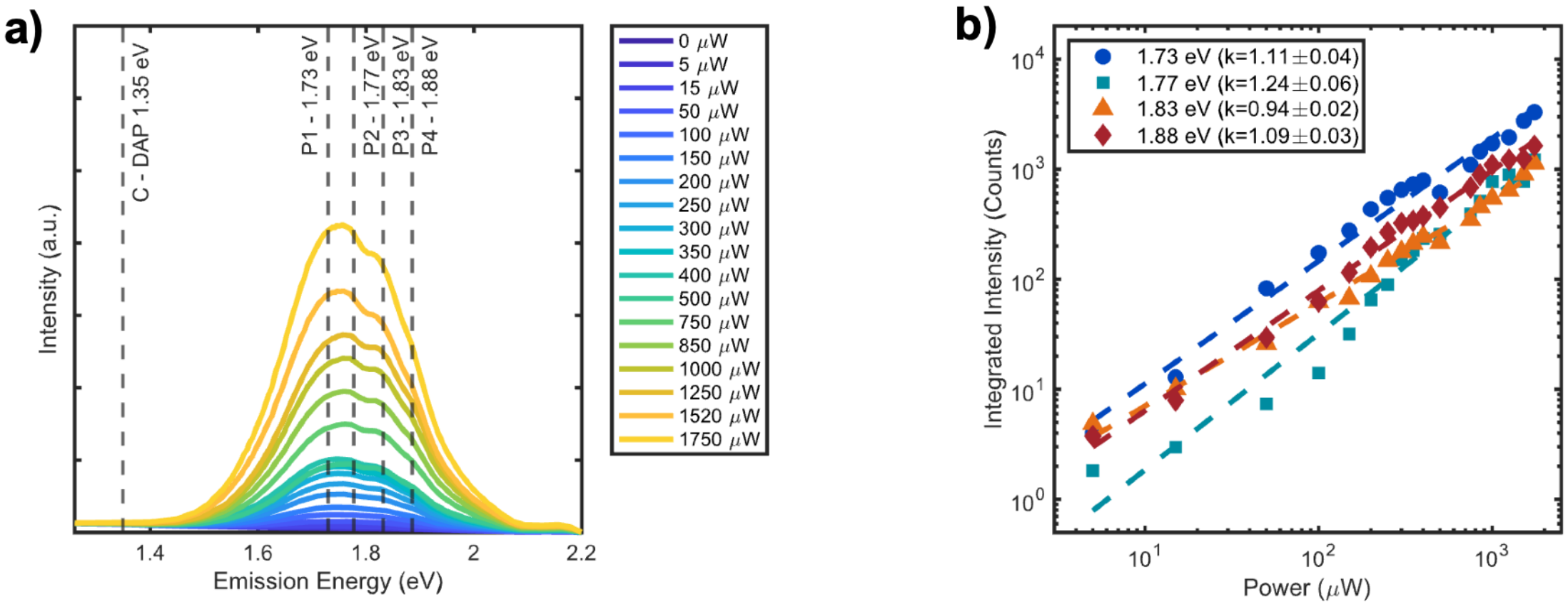

**Figure 2**: **(a)** PL power dependence test of unpassivated BAs at 300 °C. As expected, PL intensity increases with higher input power. **(b)** After P1, P2, P3, and P4 are deconvoluted from each spectral curve in **(a)**, the integrated area of each peak is plotted against power in a log-log fashion. All deconvoluted peaks track in the same fashion, linearly, supporting that all peaks originate from the same parent transition.

All deconvoluted peaks track linearly (k = ~1) with power. A linear response to power is typical of excitonic, trionic, or free carrier recombination[36]. However, excitons and trions are highly unlikely to be the source of recombination due to their binding energies being overcome by the background thermal energy at 300°C ( $k_bT \approx 49$ meV) [13,37]. Because of the linear power response and the integrated intensity vs max peak heights tracking together from Fig. 1b, we attribute all deconvoluted peaks to free carrier recombination.

Since the four major peaks all originate from the same free carrier recombination mechanism, there must be a perturbation to the transition to modify the emission energy. Due to the indirect bandgap of BAs, one likely perturbation could be the inclusion of phonon absorption and emission side bands in radiative recombination pathways. From this, we assign P1 and P2 as Stokes phonon side band transitions (assisted by phonon emission), while P3 and P4 are assigned to anti-Stokes phonon side band transitions (assisted by phonon absorption), as demonstrated in Figure 3.

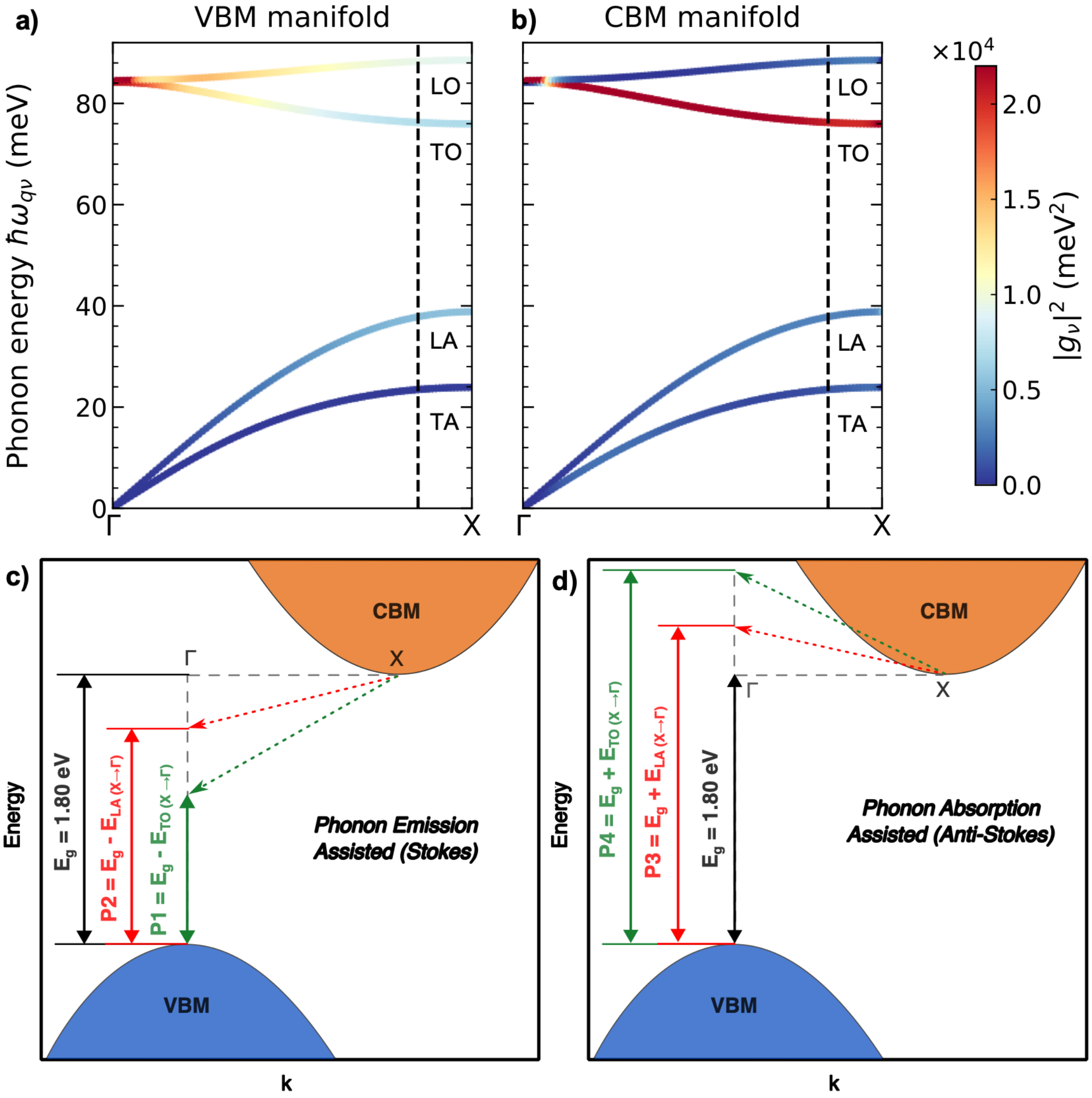

**Figure 3**: Calculated phonon dispersion of BAs along $\Gamma \rightarrow X$ colored by the manifold-averaged electron-phonon coupling magnitude $|g_v(q)|^2$ summed over degenerate phonon modes. **(a)** The four-band VBM-derived subspace and **(b)** the two-band CBM-derived subspace. The black dashed line at **q** = 0.85X marks the momentum required to connect Γ with the indirect conduction-band valley. At 0.85X, coupling to the LA mode is stronger than TA mode for both electronic subspaces. The LO mode couples more strongly in the VBM subspace, while the TO mode couples more strongly in the CBM subspace. **(c)** E-K diagram showing Stokes recombination radiative pathways where the free carrier pairs emit an optical or acoustic phonon to cross the k-space mismatch. In doing so, energy associated with the phonon is lost in the emitted photon. **(d)** Anti-Stokes recombination pathways where free carriers absorb phonons to conserve momentum. The emitted photon gains optical energy in the amount associated with the coupled phonon.

If P2 and P3 are Stokes/Anti-Stokes pairs, then the acoustic phonon energy associated with the transitions would be equal in magnitude. We can find the bandgap of the material to be the average of the two peaks which yields a bandgap energy of 1.80 eV. Likewise, the same process can be done to the P1 and P4 Stokes/anti-Stokes pair, which yields a bandgap energy of 1.80 eV. This is in good agreement with other reported values of the bandgap based on PL studies [7,18]. Similarly, the indirect bandgap of BAs determined by UV–Vis spectroscopy through Tauc-plot analysis, is also reported near 1.82–1.84 eV [1,38]. Transverse optical (TO) phonon energies from the X to Γ Brillouin zone points in BAs have been reported with a value of ~78 meV [37,39]. As shown in Figure 3, our DFT calculations align well with a TO energy of 76 meV; after summing over the degenerate TO modes, the TO contribution ($|g(q)|^2$) is approximately an order of magnitude larger than the LO contribution within the CBM manifold. Within the VBM manifold, the two optical branches have comparable coupling, with the LO contribution only approximately 30% larger. This lines up exceptionally well with the measured ~75 meV energy difference between the bandgap of 1.8 eV and P1 or P4. Additionally, our DFT calculations show the TA and LA phonons sit in the 20 to 40 meV range, with the 38 meV LA mode being favored. Again, this aligns well with the measured ~30 meV energy difference between the bandgap and P2 or P3.

Having established the distinct spectral features and their temperature evolution, we next examine the unusual thermal brightening observed in BAs. This behavior, however, is spatially dependent. At a different location on the same BAs crystal examined in Fig. 1, the PL intensity decreases with increasing temperature (Fig. 4), exhibiting conventional thermal quenching rather than brightening.

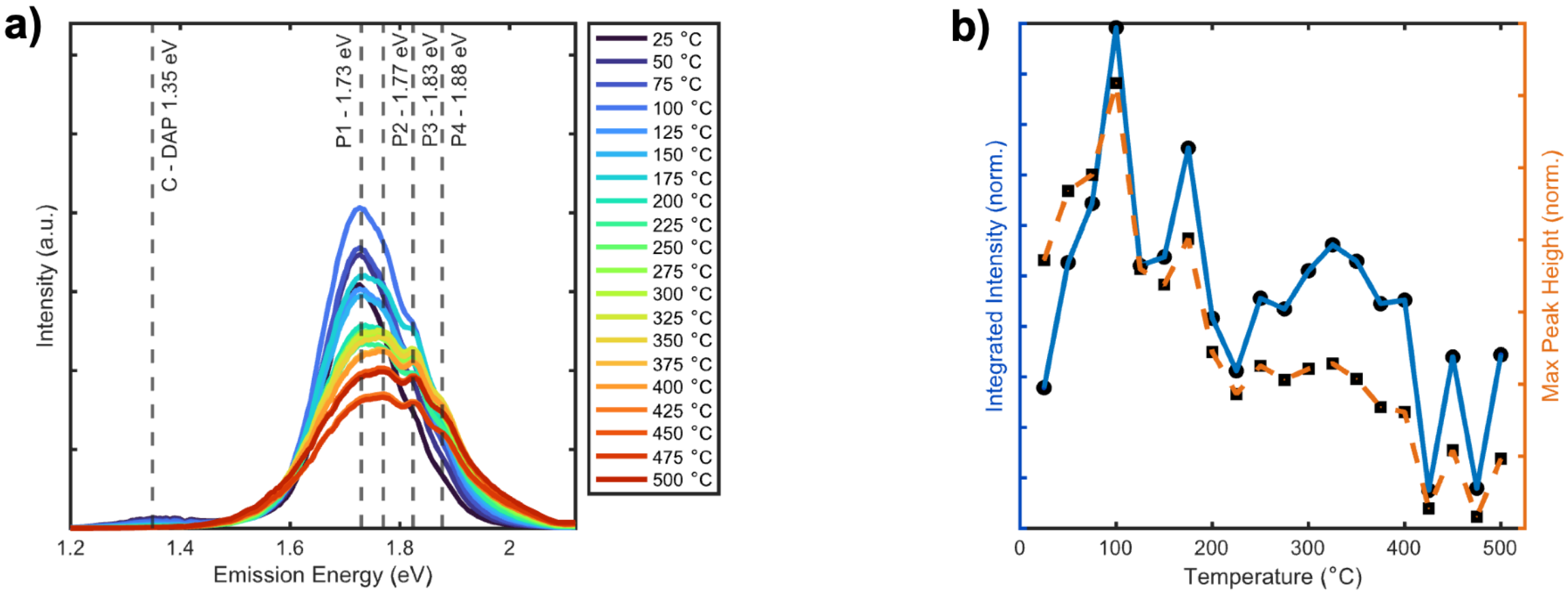

**Figure 4**: Unpassivated thermal quenching plots on the same sample probed in Figure 1. **(a)** A decrease in intensity as the temperature rises. **(b)** Tracking of integrated intensity and max peak height show an irregular evolution as temperature rises.

In indirect bandgap semiconductors, radiative processes are dependent on how strongly phonons couple to recombining carriers and the phonon occupation number $n_{ph}$, which grows with increasing temperature according to Bose-Einstein statistics [40,41]. Simultaneously, non-radiative pathways compete for recombining carriers and drives thermal quenching behavior. Non-radiative pathways are attributed to deep level defects acting as Shockley-Read-Hall (SRH) recombination sites: impurity atoms, vacancies, substitutional atoms, and surface states. [42,43]. We can model this competing mechanism with modified Arrhenius behavior:

$$I(T) = I_0 \frac{[C_{LA}^{S}(n_{LA}+1) + C_{LA}^{aS} n_{LA} + C_{TO}^{S}(n_{TO}+1) + C_{TO}^{aS} n_{TO}]}{1 + \sum_i A_i \exp(-\frac{E_{a,i}}{k_b T})}$$

$$n_{ph} = \frac{1}{\exp\left(\frac{E_{ph}}{k_b T}\right) - 1}$$

$$A_i = \frac{\tau_r}{\tau_{nr}} = \tau_r \sigma_i \upsilon_{th} N_t$$

The model shows the competing mechanisms are multi-faceted involving many effects on recombination. The numerator captures the radiative response of BAs: the Stokes and anti-Stokes phonon-electron coupling parameters, denoted by $C^{s}$ and $C^{aS}$, are appreciable in BAs and are insensitive to commonly found isotope impurities, despite their strong effect on phonon scattering [15,39,44]. The phonon occupation numbers for each of the relevant phonons $n_{ph}$ increase with higher temperature to further enhance radiative recombination of the free carriers (mapped against temperature in Fig. S5, supplemental). The denominator predominately captures the non-radiative response of BAs. Each impurity type *i* has a non-radiative lifetime $\tau_{nr}$ that inversely scales with its concentration $N_t$ and its activation energy $E_{a,i}$.

First principle calculations by Chae et al. [45] demonstrate the various types of intrinsic and common impurity defects that are favorable to form in BAs bulk crystals. Notable defects include $B_{As}$, $V_B$, $B_{As}$-$As_B$, $B_i$-$V_B$, $C_B$, $C_{As}$, $H_i$ and $As_B$. Of the intrinsic defects, it is shown the acceptors tend to have high formation energies, and thus rarely form in p-type BAs. For this letter, intrinsic defects with a formation energy of 2 eV or less are considered, in which the deep level donor $As_B$ becomes of interest. With the calculated formation energy of approximately 2.0 eV for $As_B$ under p-type conditions, a dilute-equilibrium estimate gives an $As_B$ concentration on the order of $10^{10}$ $cm^{-3}$ when evaluated at an empirical freeze-in temperature of $0.75T_{growth}$, following the approach of Kassa et al. [46], who obtained a similar temperature fraction by comparison with measured defect concentrations in GaAs. The estimated $As_B$ concentration is below concentrations reported for several established lifetime-limiting centers, such as the $Z_{1/2}$ center in 4H-SiC ($10^{12}$ $cm^{-3}$) [47] and EL2 in GaAs ($10^{16}$ $cm^{-3}$) [48]. This estimate suggests that isolated intrinsic deep donors may have a relatively low concentration, $N_t$, in BAs and may therefore make a limited contribution to nonradiative recombination. When external impurities are considered, $C_B$ can also introduce a deep donor level. Following the same model, the formation energy of 1.6 eV at p-type condition gives an impurity-rich upper boundary of $3 * 10^{12}$ $cm^{-3}$, while the actual concentration can be reduced through carbon control. In contrast, although $Si_B$ shows a much lower formation energy of 0.8 eV, the (+1/0) transition level is much shallower at ~0.14 eV below CBM and is expected primarily to compensate holes rather than act as an efficient SRH recombination center, especially at high temperatures. Further studies could quantitatively compare phonon-assisted radiative rates against nonradiative recombination with explicit calculations of defect capture coefficients, $\sigma_i$, and SRH lifetimes, $\tau_{nr}$, which are beyond the scope of this work.

Although intrinsic defects within the bulk of the material cannot readily be modified in BAs after growth, surface states can be. Chemical etching of surface states followed by subsequent passivation with an inert layer has been shown to reduce dangling bonds and impurity states in many material systems [49–51]. As such, figure 5 shows temperature dependent PL of BAs passivated with $Al_2O_3$ at one location with negative thermal quenching behavior and another with thermal quenching behavior.

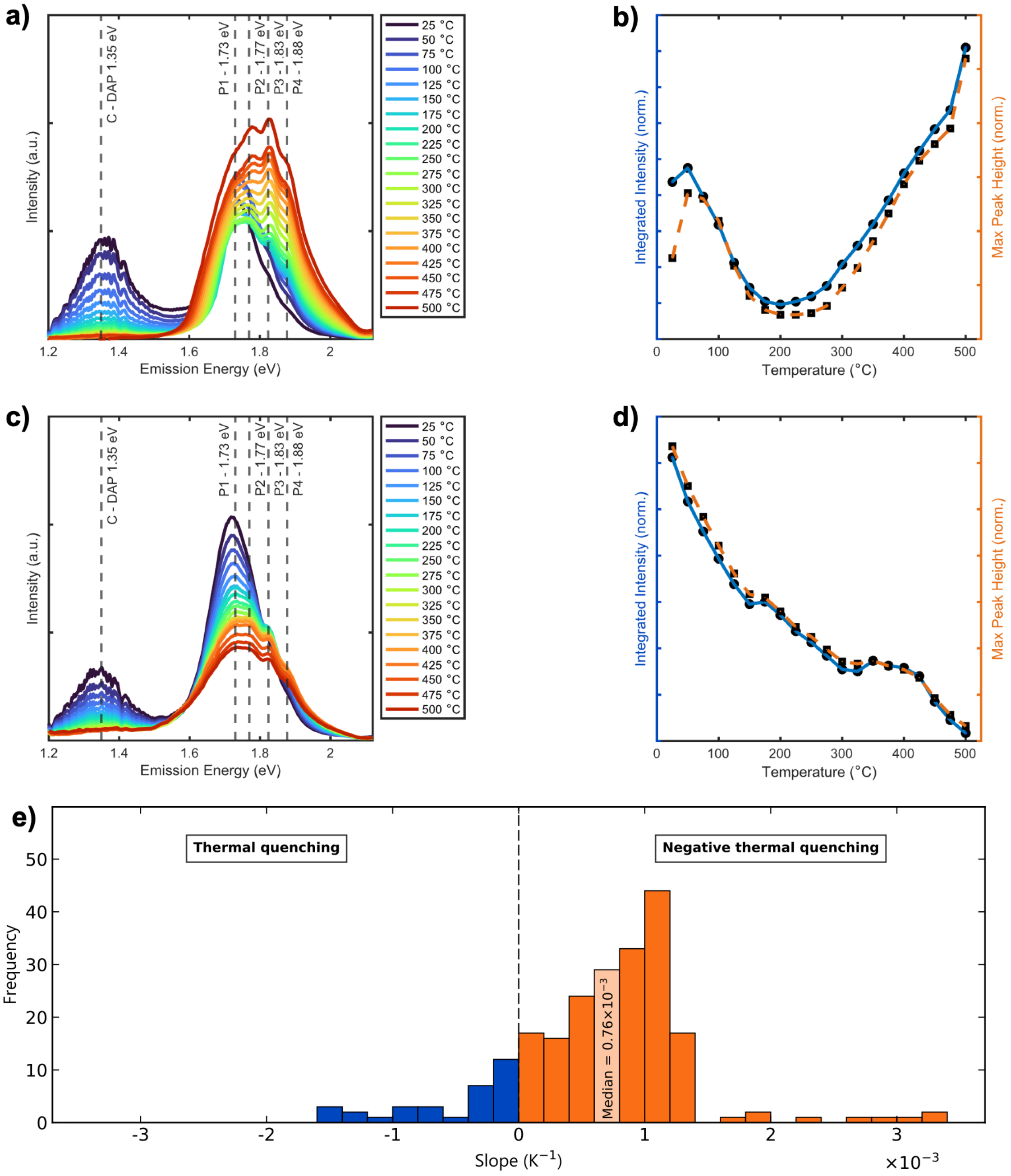

**Figure 5**: Temperature-dependent PL of $Al_2O_3$-passivated BAs. **(a)** Predominant negative thermal quenching PL sweep of passivated BAs and **(c)** a thermal quenched spot on the same sample. **(b, d)** Tracking the integrated intensity and max peak height of the PL spectra yields a much smoother trend compared to unpassivated BAs. **(e)** A 50 $μm^2$ area PL scan of 221 points conducted on the surface of passivated BAs yields an intensely left skewed distribution of negatively thermal quenched regions. The overwhelming primary response in high temperature PL is negative thermal quenching. The slopes are calculated from a regression of the PL intensities over the temperature sweep and then normalized against the low temperature intensity.

As demonstrated in Figure 5, surface passivation dramatically affects the evolution of the PL response against temperature, regardless of the overall quenching behavior for a given location. Thus, we attribute irregular evolution of intensity against temperature to surface states. Sample locations that experience dramatic negative thermal quenching are observed to have an apparent thermal quenching regime up until 225 °C. A possible explanation for this is shallow defects like C, Si, and O have not yet been quenched and contribute non-radiative pathways to recombination below 225°C. Above 225 °C, shallow defects lose trapped carriers to thermal excitation and phonon assisted radiative recombination dominates due to an increase in phonon density. Excitons are also expected to be quenched around this energy range as supported by hydrogenic modelling of BAs. Its excitonic binding energy can be calculated as 43 meV [18,37], which correlates to a temperature of 226 °C from $k_bT \approx 43$ meV. Explicitly, P1 at temperatures below 225°C may be ascribed to $E_{P1} = E_g - E_x - E_{LA\,(X \rightarrow \Gamma)}$ where $E_x$ is the binding energy of the free exciton. Above 225 °C, $E_x$ is quenched and the TO($X \rightarrow \Gamma$) phonon occupation number $n_{TO}^{S}$ increases, thus making the P1 transition follow $E_{P1} = E_g - E_{TO\,(X \rightarrow \Gamma)}$.

High-temperature PL reveals strong phonon assisted recombination behavior due to the indirect bandgap nature of BAs. Power dependence PL measurements confirm free carrier recombination as the primary radiative mechanism at 300 °C. We have also found temperatures above 225 °C yield Stokes and anti-Stokes phonon assisted recombination with ~75 meV TO($X \rightarrow \Gamma$) phonons and ~30 meV LA($X \rightarrow \Gamma$) phonons, which align closely with first principles predicted phonon energies and literature reported Raman values. From the Stokes and anti-Stokes pairs, we can estimate the bandgap energy to be ~1.80 eV. We also notably demonstrate rare negative thermal quenching behavior as the primary PL response to increasing temperature in BAs. The high formation energies of intrinsic deep-level defects suggests that intrinsic SRH recombination centers may occur at low concentration in BAs, consistent with the observed thermal brightening. An irregular evolution of quenching behavior with temperature depends heavily on surface states but can become regular with passivation. Because PL intensity is not merely preserved but actively enhanced up to 500 °C, BAs is positioned as a promising candidate for high-temperature optoelectronic applications. These results motivate future studies of BAs' emission properties under sustained high-temperature operation.

This work is supported by the National Science Foundation under grant no. 2329109 and is supported in part by funds from federal agency and industry partners as specified in the Future of Semiconductors (FuSe) program. This work used the Anvil cluster at Purdue University through allocation DMR200031 from the Advanced Cyberinfrastructure Coordination Ecosystem: Services & Support (ACCESS) program, which is supported by U.S. National Science Foundation grants No. 2138259, No. 2138286, No. 2138307, No. 2137603, and No. 2138296.

## References

[1] J.S. Kang, M. Li, H. Wu, H. Nguyen, and Y. Hu, “Basic physical properties of cubic boron arsenide,” Appl. Phys. Lett. **115**(12), 122103 (2019).

[2] J.S. Kang, M. Li, H. Wu, H. Nguyen, and Y. Hu, “Experimental observation of high thermal conductivity in boron arsenide,” Science **361**(6402), 575–578 (2018).

[3] T. Feng, L. Lindsay, and X. Ruan, “Four-phonon scattering significantly reduces intrinsic thermal conductivity of solids,” Phys. Rev. B **96**(16), 161201 (2017).

[4] S. Li, Q. Zheng, Y. Lv, X. Liu, X. Wang, P.Y. Huang, D.G. Cahill, and B. Lv, “High thermal conductivity in cubic boron arsenide crystals,” Science **361**(6402), 579–581 (2018).

[5] K. Chen, B. Song, N.K. Ravichandran, Q. Zheng, X. Chen, H. Lee, H. Sun, S. Li, G.A.G. Udalamatta Gamage, F. Tian, Z. Ding, Q. Song, A. Rai, H. Wu, P. Koirala, A.J. Schmidt, K. Watanabe, B. Lv, Z. Ren, L. Shi, D.G. Cahill,

T. Taniguchi, D. Broido, and G. Chen, “Ultrahigh thermal conductivity in isotope-enriched cubic boron nitride,” Science **367**(6477), 555–559 (2020).

[6] W. Liu, P. Koirala, E.R. Glaser, H. Wu, A. Kondusamy, N. Dhale, M.S. Patel, S. White, J.C. Culbertson, and J.A. Freitas, “High-yield growth of high-quality cubic BAs single crystals using the Bridgman method,” Applied Physics Letters **126**(8), (2025).

[7] P. Koirala, W. Liu, H. Wu, A.L.N. Kondusamy, N. Dhale, E.R. Glaser, S. White, J.C. Culbertson, J.A. Freitas Jr., and B. Lv, “A flux growth technique for high quality cubic boron arsenide bulk single crystals,” Appl. Phys. Lett. **123**(20), 201901 (2023).

[8] M. Li, H. Wu, Z. Qin, C. Su, H.D. Nguyen, and Y. Hu, “Phonon focusing at room temperature,” Nat. Phys., 1–6 (2026).

[9] J. Shin, G.A. Gamage, Z. Ding, K. Chen, F. Tian, X. Qian, J. Zhou, H. Lee, J. Zhou, L. Shi, T. Nguyen, F. Han, M. Li, D. Broido, A. Schmidt, Z. Ren, and G. Chen, “High ambipolar mobility in cubic boron arsenide,” Science **377**(6604), 437–440 (2022).

[10] S. Yue, F. Tian, X. Sui, M. Mohebinia, X. Wu, T. Tong, Z. Wang, B. Wu, Q. Zhang, Z. Ren, J. Bao, and X. Liu, “High ambipolar mobility in cubic boron arsenide revealed by transient reflectivity microscopy,” Science **377**(6604), 433–436 (2022).

[11] T.-H. Liu, B. Song, L. Meroueh, Z. Ding, Q. Song, J. Zhou, M. Li, and G. Chen, “Simultaneously high electron and hole mobilities in cubic boron-V compounds: BP, BAs, and BSb,” Phys. Rev. B **98**(8), 081203 (2018).

[12] S. Yue, G.A. Gamage, M. Mohebinia, D. Mayerich, V. Talari, Y. Deng, F. Tian, S. Dai, H. Sun, V.G. Hadjiev, W. Zhang, G. Feng, J. Hu, D. Liu, Z. Wang, Z. Ren, and J. Bao, “Photoluminescence mapping and time-domain thermo-photoluminescence for rapid imaging and measurement of thermal conductivity of boron arsenide,” Materials Today Physics **13**, 100194 (2020).

[13] B. Song, K. Chen, K. Bushick, K.A. Mengle, F. Tian, G.A.G.U. Gamage, Z. Ren, E. Kioupakis, and G. Chen, “Optical properties of cubic boron arsenide,” Appl. Phys. Lett. **116**(14), 141903 (2020).

[14] I. Bravić, and B. Monserrat, “Finite temperature optoelectronic properties of BAs from first principles,” Phys. Rev. Mater. **3**(6), 065402 (2019).

[15] T. Lin, F. Pan, G. Ye, S. Sukumaran, C. Nnokwe, A.B. Niyikiza, W.A. Smith, S.B. Bayne, R. He, Z. Ren, and H. Zhu, “Exceptional Optical Phonon Coherence in Enriched Cubic Boron Arsenide via Suppression of Three-Phonon Scattering,” Phys. Rev. Lett. **136**(11), 116903 (2026).

[16] P. Koirala, W. Liu, H. Wu, A.L.N. Kondusamy, N. Dhale, E.R. Glaser, S. White, J.C. Culbertson, J.A. Freitas Jr., and B. Lv, “A flux growth technique for high quality cubic boron arsenide bulk single crystals,” Appl. Phys. Lett. **123**(20), 201901 (2023).

[17] X. Meng, A. Singh, R. Juneja, Y. Zhang, F. Tian, Z. Ren, A.K. Singh, L. Shi, J.-F. Lin, and Y. Wang, “Pressure-Dependent Behavior of Defect-Modulated Band Structure in Boron Arsenide,” Advanced Materials **32**(45), 2001942 (2020).

[18] J.L. Lyons, J.B. Varley, E.R. Glaser, J.A. Freitas Jr., J.C. Culbertson, F. Tian, G.A. Gamage, H. Sun, H. Ziyaee, and Z. Ren, “Impurity-derived p-type conductivity in cubic boron arsenide,” Appl. Phys. Lett. **113**(25), 251902 (2018).

[19] A. Sabbar, S. Madhusoodhanan, S. Al-Kabi, B. Dong, J. Wang, S. Atcitty, R. Kaplar, D. Ding, A. Mantooth, S.-Q. Yu, and Z. Chen, “High Temperature and Power Dependent Photoluminescence Analysis on Commercial Lighting and Display LED Materials for Future Power Electronic Modules,” Sci Rep **9**, 16758 (2019).

[20] G. Lee, A. Borel, T. Taniguchi, K. Watanabe, F. Sirotti, and F. Cadiz, “High-temperature activation of single-photon emitters in monolayer WS2,” 2D Mater. **13**(2), 021005 (2026).

[21] Z. Ren, S. Park, C.-Y. Huang, M. Weiss, G.M. Latham, A. Waseem, H. Roberts, X. Wu, A.T. Wang, H.-C. Kuo, R.-H. Horng, and X. Li, “High-Temperature Photoluminescence Study of MOCVD-Grown β-Ga2O3: Effects of Doping and Crystallinity,” ACS Appl. Electron. Mater. **7**(22), 10364–10374 (2025).

[22] R. Kaupmees, P. Walke, L. Madauß, A. Maas, E. Pollmann, M. Schleberger, M. Grossberg, and J. Krustok, “The effect of elevated temperatures on excitonic emission and degradation processes of WS2 monolayers,” Phys. Chem. Chem. Phys. **22**(39), 22609–22616 (2020).

[23] Y. Zhou, C. Li, P. Koirala, G.A. Gamage, H. Wu, S. Li, N.K. Ravichandran, H. Lee, A. Dolocan, B. Lv, D. Broido, Z. Ren, and L. Shi, “Peak thermal conductivity measurements of boron arsenide crystals,” Phys. Rev. Mater. **6**(6), L061601 (2022).

[24] B. Lv, Y. Lan, X. Wang, Q. Zhang, Y. Hu, A.J. Jacobson, D. Broido, G. Chen, Z. Ren, and C.-W. Chu, “Experimental study of the proposed super-thermal-conductor: BAs,” Appl. Phys. Lett. **106**(7), 074105 (2015).

[25] P. Hohenberg, and W. Kohn, “Inhomogeneous Electron Gas,” Phys. Rev. **136**(3B), B864–B871 (1964).

[26] W. Kohn, and L.J. Sham, “Self-Consistent Equations Including Exchange and Correlation Effects,” Phys. Rev. **140**(4A), A1133–A1138 (1965).

[27] P. Giannozzi, S. Baroni, N. Bonini, M. Calandra, R. Car, C. Cavazzoni, D. Ceresoli, G.L. Chiarotti, M. Cococcioni, I. Dabo, A. Dal Corso, S. de Gironcoli, S. Fabris, G. Fratesi, R. Gebauer, U. Gerstmann, C. Gougoussis, A. Kokalj, M. Lazzeri, L. Martin-Samos, N. Marzari, F. Mauri, R. Mazzarello, S. Paolini, A. Pasquarello, L. Paulatto, C. Sbraccia, S. Scandolo, G. Sclauzero, A.P. Seitsonen, A. Smogunov, P. Umari, and R.M. Wentzcovitch, “QUANTUM ESPRESSO: a modular and open-source software project for quantum simulations of materials,” J. Phys.: Condens. Matter **21**(39), 395502 (2009).

[28] P. Giannozzi, O. Andreussi, T. Brumme, O. Bunau, M. Buongiorno Nardelli, M. Calandra, R. Car, C. Cavazzoni, D. Ceresoli, M. Cococcioni, N. Colonna, I. Carnimeo, A. Dal Corso, S. de Gironcoli, P. Delugas, R.A. DiStasio, A. Ferretti, A. Floris, G. Fratesi, G. Fugallo, R. Gebauer, U. Gerstmann, F. Giustino, T. Gorni, J. Jia, M. Kawamura, H.-Y. Ko, A. Kokalj, E. Küçükbenli, M. Lazzeri, M. Marsili, N. Marzari, F. Mauri, N.L. Nguyen, H.-V. Nguyen, A. Otero-de-la-Roza, L. Paulatto, S. Poncé, D. Rocca, R. Sabatini, B. Santra, M. Schlipf, A.P. Seitsonen, A. Smogunov, I. Timrov, T. Thonhauser, P. Umari, N. Vast, X. Wu, and S. Baroni, “Advanced capabilities for materials modelling with Quantum ESPRESSO,” J. Phys.: Condens. Matter **29**(46), 465901 (2017).

[29] D.R. Hamann, “Optimized norm-conserving Vanderbilt pseudopotentials,” Phys. Rev. B **88**(8), 085117 (2013).

[30] J.P. Perdew, K. Burke, and M. Ernzerhof, “Generalized Gradient Approximation Made Simple,” Phys. Rev. Lett. **77**(18), 3865–3868 (1996).

[31] M.J. van Setten, M. Giantomassi, E. Bousquet, M.J. Verstraete, D.R. Hamann, X. Gonze, and G.-M. Rignanese, “The PseudoDojo: Training and grading a 85 element optimized norm-conserving pseudopotential table,” Computer Physics Communications **226**, 39–54 (2018).

[32] S. Baroni, S. de Gironcoli, A. Dal Corso, and P. Giannozzi, “Phonons and related crystal properties from density-functional perturbation theory,” Rev. Mod. Phys. **73**(2), 515–562 (2001).

[33] H. Lee, S. Poncé, K. Bushick, S. Hajinazar, J. Lafuente-Bartolome, J. Leveillee, C. Lian, J.-M. Lihm, F. Macheda, H. Mori, H. Paudyal, W.H. Sio, S. Tiwari, M. Zacharias, X. Zhang, N. Bonini, E. Kioupakis, E.R. Margine, and F. Giustino, “Electron–phonon physics from first principles using the EPW code,” Npj Comput Mater **9**(1), 156 (2023).

[34] F. Giustino, “Electron-phonon interactions from first principles,” Rev. Mod. Phys. **89**(1), 015003 (2017).

[35] N. Marzari, A.A. Mostofi, J.R. Yates, I. Souza, and D. Vanderbilt, “Maximally localized Wannier functions: Theory and applications,” Rev. Mod. Phys. **84**(4), 1419–1475 (2012).

[36] Z. He, W. Xu, Y. Zhou, X. Wang, Y. Sheng, Y. Rong, S. Guo, J. Zhang, J.M. Smith, and J.H. Warner, “Biexciton Formation in Bilayer Tungsten Disulfide,” ACS Nano **10**(2), 2176–2183 (2016).

[37] K. Bushick, K. Mengle, N. Sanders, and E. Kioupakis, “Band structure and carrier effective masses of boron arsenide: Effects of quasiparticle and spin-orbit coupling corrections,” Appl. Phys. Lett. **114**(2), 022101 (2019).

[38] H. Zhong, F. Pan, S. Yue, C. Qin, V. Hadjiev, F. Tian, X. Liu, F. Lin, Z. Wang, and J. Bao, “Idealizing Tauc Plot for Accurate Bandgap Determination of Semiconductor with Ultraviolet–Visible Spectroscopy: A Case Study for Cubic Boron Arsenide,” J. Phys. Chem. Lett. **14**(29), 6702–6708 (2023).

[39] A. Rai, “Effect of isotope disorder on the Raman spectra of cubic boron arsenide,” Phys. Rev. Mater. **5**(1), (2021).

[40] C. Kittel, *Introduction to Solid State Physics*, 8th ed. (John Wiley & Sons, Hoboken, NJ, 2005).

[41] G.G. Macfarlane, T.P. McLean, J.E. Quarrington, and V. Roberts, “Fine Structure in the Absorption-Edge Spectrum of Si,” Phys. Rev. **111**(5), 1245–1254 (1958).

[42] M.A. Reshchikov, “Temperature dependence of defect-related photoluminescence in III-V and II-VI semiconductors,” J. Appl. Phys. **115**(1), 012010 (2014).

[43] Y. Shu, B.S. Fales, W.-T. Peng, and B.G. Levine, “Understanding Nonradiative Recombination through Defect-Induced Conical Intersections,” J. Phys. Chem. Lett. **8**(17), 4091–4099 (2017).

[44] “Isotope-Enriched Cubic Boron Arsenide with Ultrahigh Thermal Conductivity - Kim - 2025 - Advanced Science - Wiley Online Library,” (n.d.).

[45] S. Chae, K. Mengle, J.T. Heron, and E. Kioupakis, “Point defects and dopants of boron arsenide from first-principles calculations: Donor compensation and doping asymmetry,” Appl. Phys. Lett. **113**(21), 212101 (2018).

[46] G. Kassa, Z. Yuan, M.R. Hasan, G.L. Esparza, D.P. Fenning, G. Hautier, K. Kovnir, and J. Liu, “BaCd2P2: A Promising Impurity-Tolerant Counterpart of GaAs for Photovoltaics,” Advanced Optical Materials **14**(18), e03820 (2026).

[47] J. Erlekampf, M. Rommel, K. Rosshirt-Lilla, B. Kallinger, P. Berwian, J. Friedrich, and T. Erlbacher, “Lifetime limiting defects in 4H-SiC epitaxial layers: The influence of substrate originated defects,” Journal of Crystal Growth **560–561**, 126033 (2021).

[48] A.V. Markov, A.Y. Polyakov, N.B. Smirnov, A.V. Govorkov, V.I. Biberin, N.S. Korovin, V.N. Gavrin, G.D. Efimov, A.V. Kalikhov, Y.P. Kozlova, E.P. Veretenkin, V.K. Eremin, E.M. Verbitskaya, and T.J. Bowles,

“Electrical properties and deep levels in bulk solution grown GaAs crystal,” Solid-State Electronics **46**(12), 2161–2168 (2002).

[49] H. Angermann, J. Rappich, and C. Klimm, “Wet-chemical treatment and electronic interface properties of silicon solar cell substrates,” Centr.Eur.j.Phys. **7**(2), 363–370 (2009).

[50] A. Higuera-Rodriguez, B. Romeira, S. Birindelli, L.E. Black, E. Smalbrugge, P.J. van Veldhoven, W.M.M. Kessels, M.K. Smit, and A. Fiore, “Ultralow Surface Recombination Velocity in Passivated InGaAs/InP Nanopillars,” Nano Lett. **17**(4), 2627–2633 (2017).

[51] J. Yan, W. Lu, J. Li, K. Huang, J. Kang, and R. Zhang, “Enhancing the Performance of Micro LEDs via Lightweight Atomic Charge-Matching Passivation,” Advanced Optical Materials **13**(24), 2500796 (2025).

# Supplemental material for:

# Anomalous Thermal Brightening of Photoluminescence in Boron Arsenide

Gavin M. Latham[1,2], Ethan Thompson[1,2], Xiao Zhang[3], Mahammed S. Patel[4], Rajiv Premkumar[2], Henry Roberts[2], Moriah Weiss[5], Yulin Zhu[4], Aswin Kondusamy[4], Bing Lv[4], Emmanouil Kioupakis[3], and Xiuling Li[1,2,5,*]

*[1] Texas Materials Institute, The University of Texas at Austin, Austin, TX 78714, USA*

*[2] Microelectronics Research Center, Chandra Family Department of Electrical and Computer Engineering, The University of Texas at Austin, Austin, TX 78758, USA*

*[3] Department of Materials Science and Engineering, University of Michigan; Ann Arbor, Michigan 48109, USA*

*[4] Department of Physics, The University of Texas at Dallas; Dallas, 75080, USA*

*[5] Department of Chemistry, The University of Texas at Austin, Austin, TX 78712, USA*

**Corresponding author: Xiuling.li@utexas.edu*

BAs samples were synthesized using the modified chemical vapor transport (CVT) method. High-purity crystalline natural boron (B) (99.999%, Alfa Aesar), purified arsenic (As) chunks (99.9999%, Alfa Aesar), are mixed together with I2 flakes (99.99%, Alfa Aesar) as a transport agent at a volumetric loading of 13.6 mg $cm^{-3}$, into a quartz ampule inside an argon-filled glovebox where the $O_2$ and $H_2O$ levels were maintained below 0.1 ppm.

After loading, the ampoules were flame-sealed under vacuum. The sealed tube was placed horizontally in a two-zone tube furnace and heated the charge zone to 870-900 °C over the course of 20 hours, with the growth zone at 820-850 °C, kept it for 10-14 days, followed by slow cooling to 780 °C. These conditions reproducibly yielded high-quality, millimeter-sized BAs crystals, suitable for measurements.

At temperatures above 300 °C, the PL detector begins to measure thermal contributions from black body radiation. The PL data reported in the main text is data with the thermal background removed. This was done by collecting a PL spectra with the 532nm laser on, such that photoexcitation may occur in the BAs samples, and then a spectra collection was taken with the laser off such that the detector may read the thermal background alone. This is done for every single PL spectra. Figure S1 demonstrates this process:

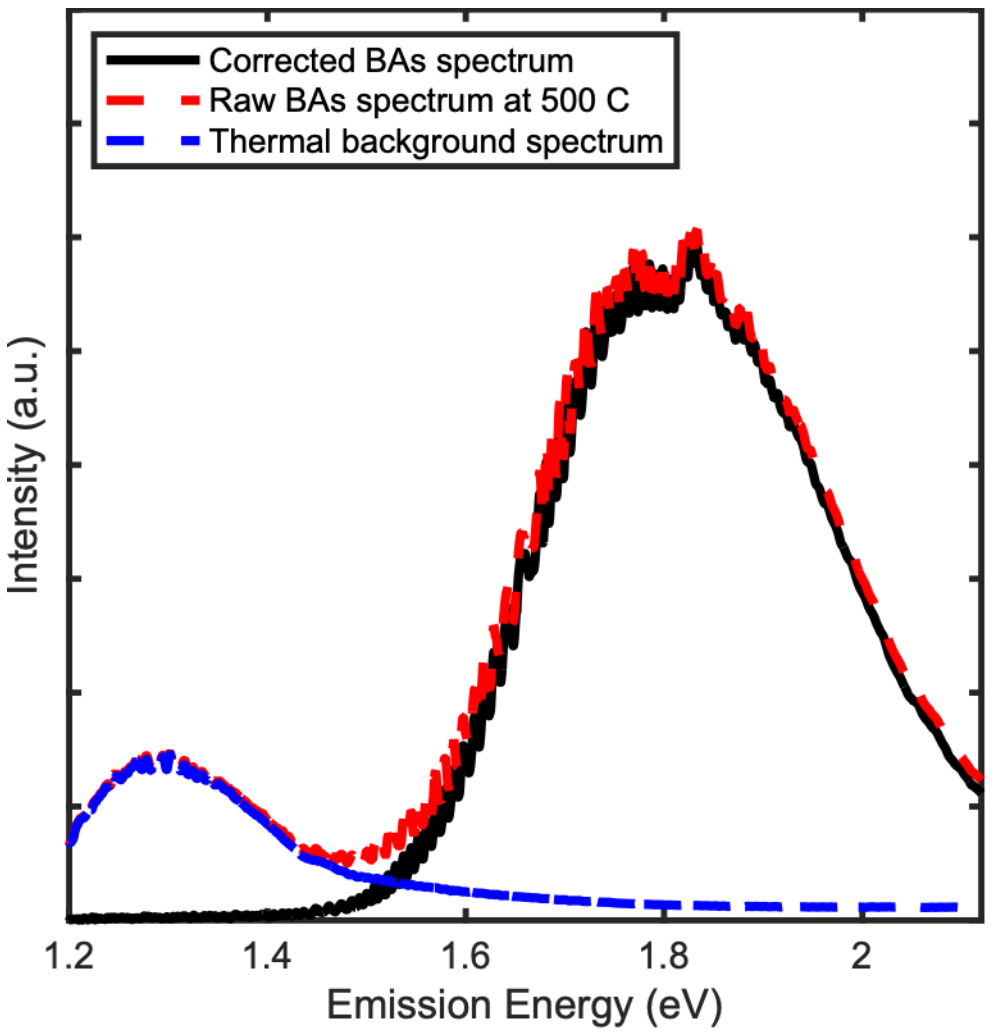

**Figure S1:** The raw PL spectrum collected of the BAs at 500 °C is shown in red. The laser is then powered off and a measurement of the thermal background is taken, as shown in blue. The blue data is then subtracted from the red data, which results in the black data set.

After thermal background subtraction, the system response that occurs in the PL system is corrected for. Through comparison between a known tungsten halogen lamp spectrum and the measured spectrum of that lamp source on our system, a spectral correction curve was generated by dividing the known emission spectrum of the calibrated tungsten reference lamp by its experimentally measured spectrum. The system response correction curve is then multiplied by the filtered data to yield instrument-independent, relative emission intensities. This is demonstrated in Figure S2:

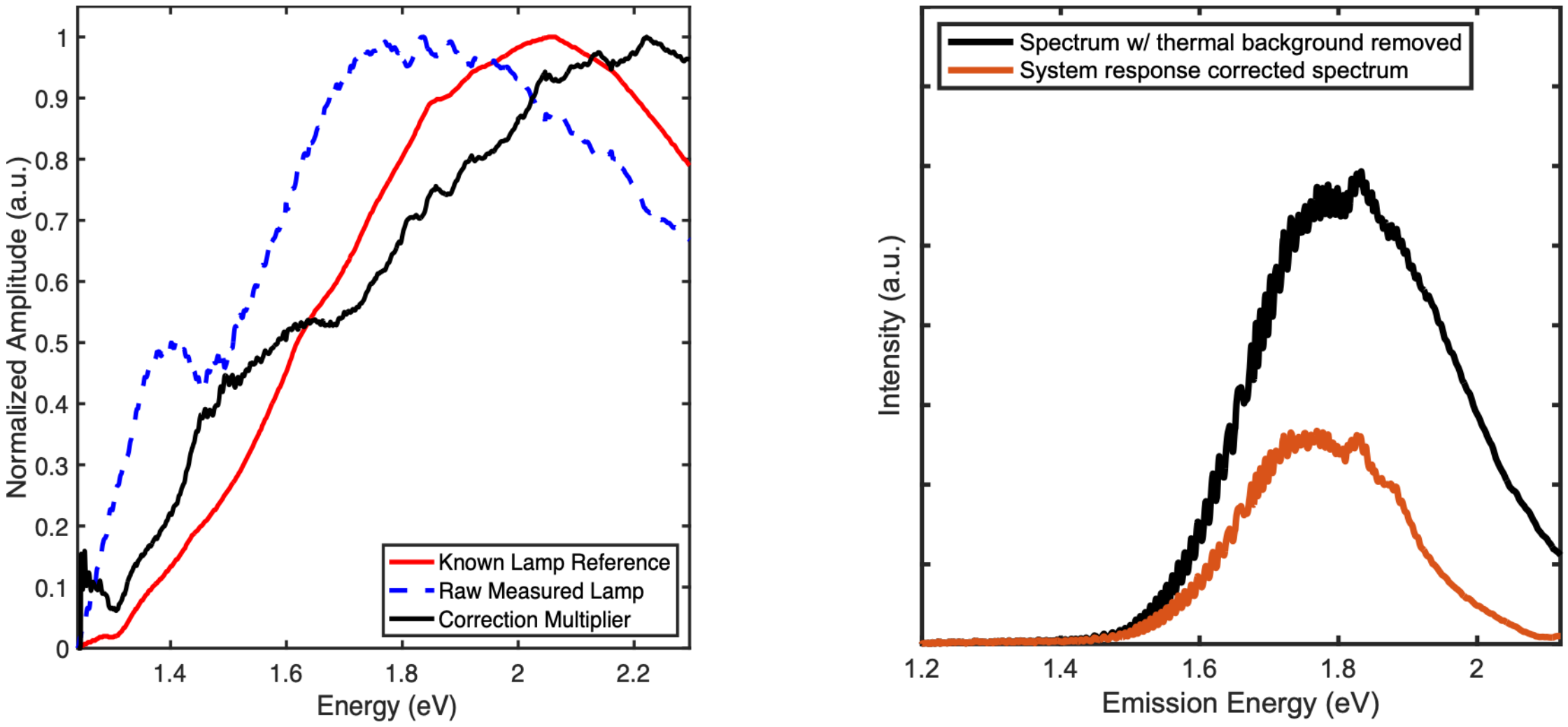

**Figure S2: (a)** The process of collecting the system response multiplier from the measured lamp spectrum against the known spectral response. This response is multiplied against the spectrum with the thermal background removed and results in the system response curve as shown in **(b)**.

Lastly, etaloning from the Si CCD detector is smoothed for each collected spectra using a $3^{rd}$ order Savisky-Golay filter with a 131-point frame size. This is demonstrated in Figure S3:

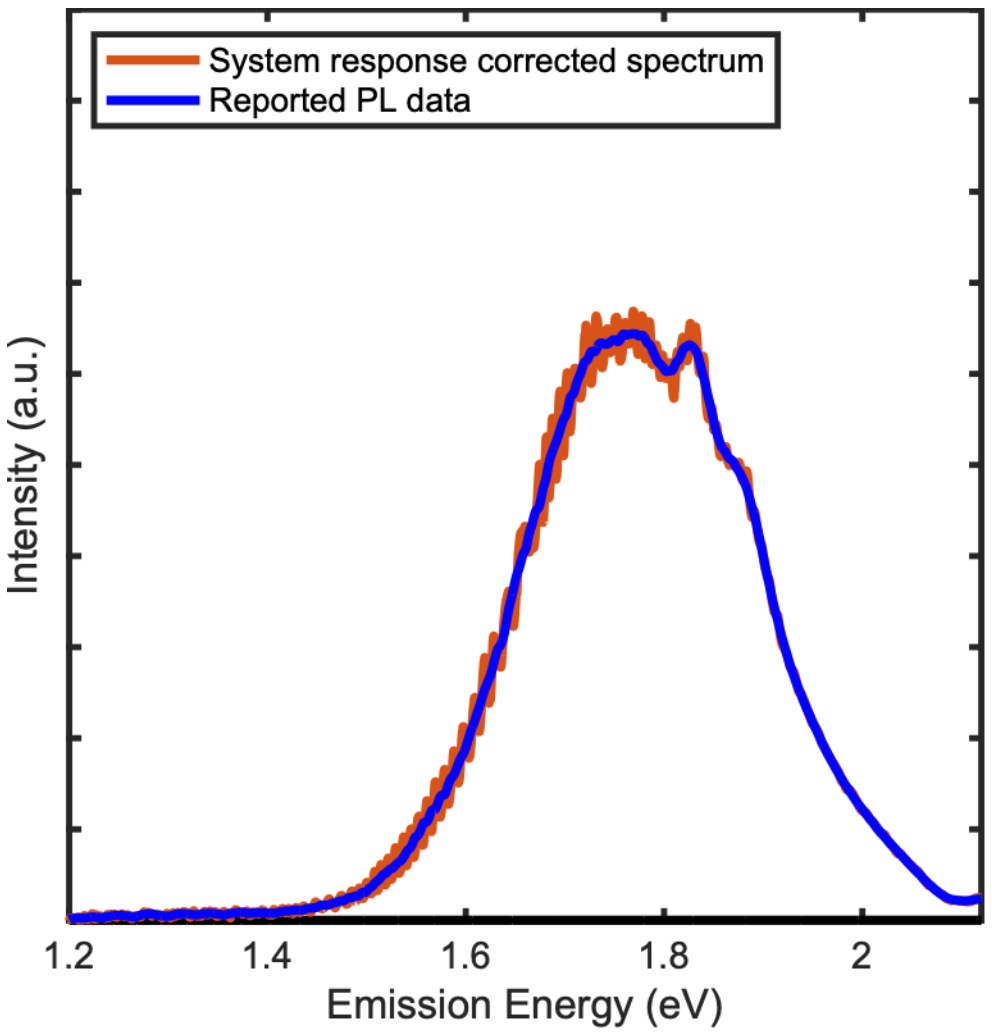

**Figure S3:** The data shown in red is the data set that has the thermal background contribution with the system response correction applied. After a Savisky-Golay filter is applied, the etaloning is removed as shown in blue. This is the reported data in the main text for every spectrum. The smoothing method was corroborated with a Fast Fourier Transform (FFT) smoothing technique and both yielded consistent results.

Each PL spectra collected for the power dependence test is deconvoluted with Voigt curves centered around the four major peaks. They are first corrected for thermal background, system response, and filtered for detector etaloning. The Voigt parameters were optimized using a hybrid grid-search and non-negative linear least-squares (NNLS) scheme. To maintain physical stability across excitation powers, fitting was initialized in the low power regime and constrained within a small drift window of 2 meV. At each power step, the previous fitted parameters are used to act as the starting point for the new fitting procedure. All $R^2$ values are greater than 0.99, meaning a high quality of fit. This is demonstrated in Figure S4:

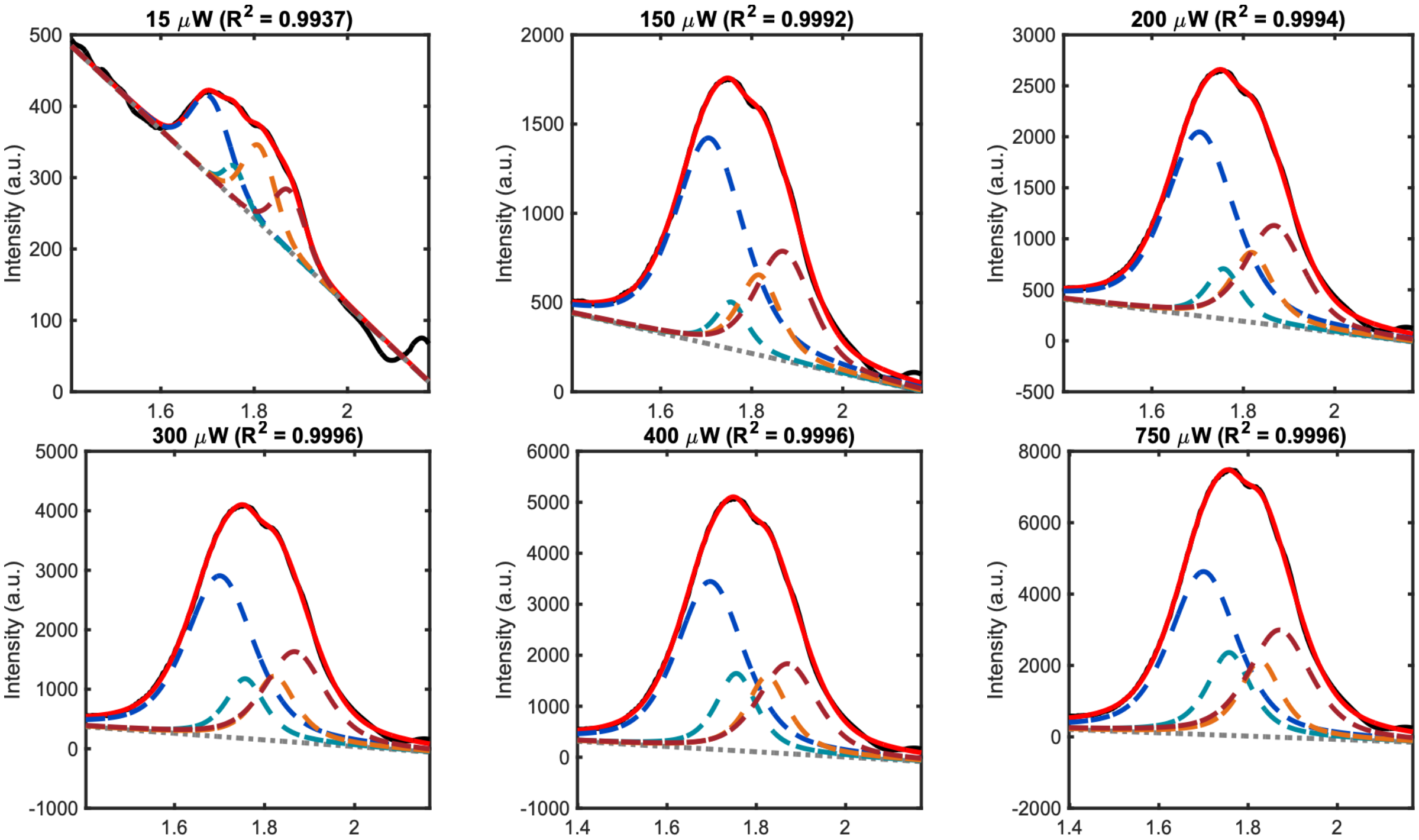

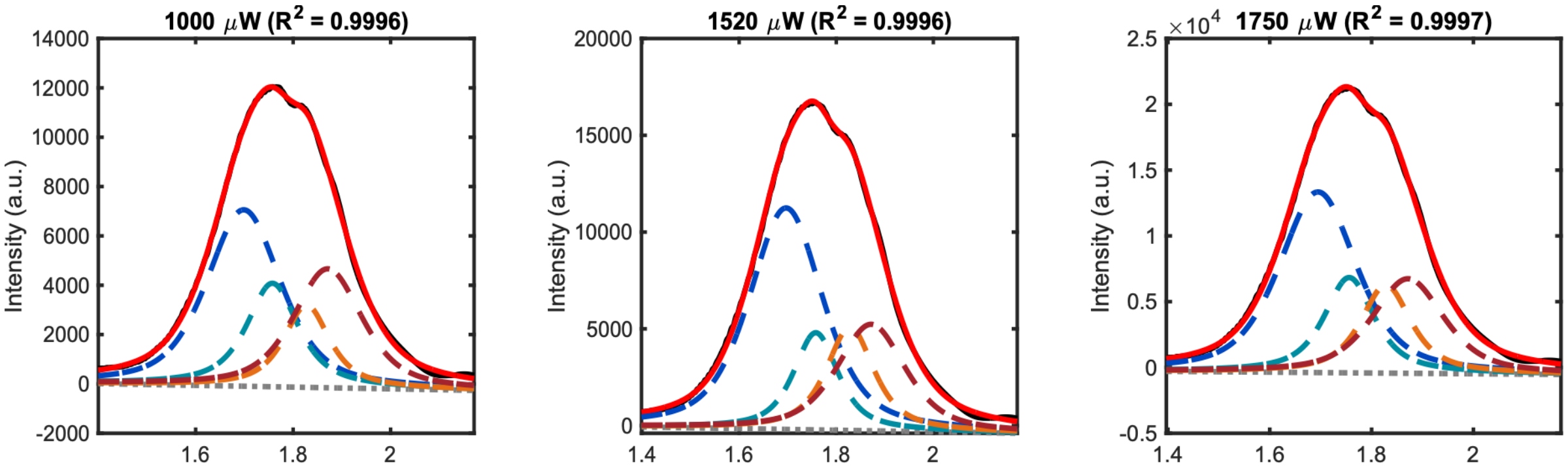

**Figure S4:** Deconvoluted spectra encompassing most of the power range. P1, P2, P3, and P4 exhibit minimal peak shift. It should be noted that the area under each curve depends heavily on initial conditions and may not reflect the absolute true nature for the system, despite a very optimized fit. However, the integrated areas are fairly consistent with the phonon occupancy results highlighted in Figure S5.

Because the phonon occupancy, $n_\nu(T)$ , within the crystal will follow Bose-Einstein statistics, we expect the number of phonons to increase with higher temperatures. This behavior largely describes why emitted phonons have a higher density compared to absorbed phonons; an important concept for intensity comparison between P1 and P4 or P2 and P3. Additionally, we can understand how phonons couple to carriers with the free carriers which helps us compare the intensities of optical modes to acoustic modes, like P1 to P2 or P3 to P4. This is captured with the phonon matrix element $|g_\nu|^2$. We can capture both of these mechanisms by multiplying the occupation number against the matrix element as shown in Figure S5:

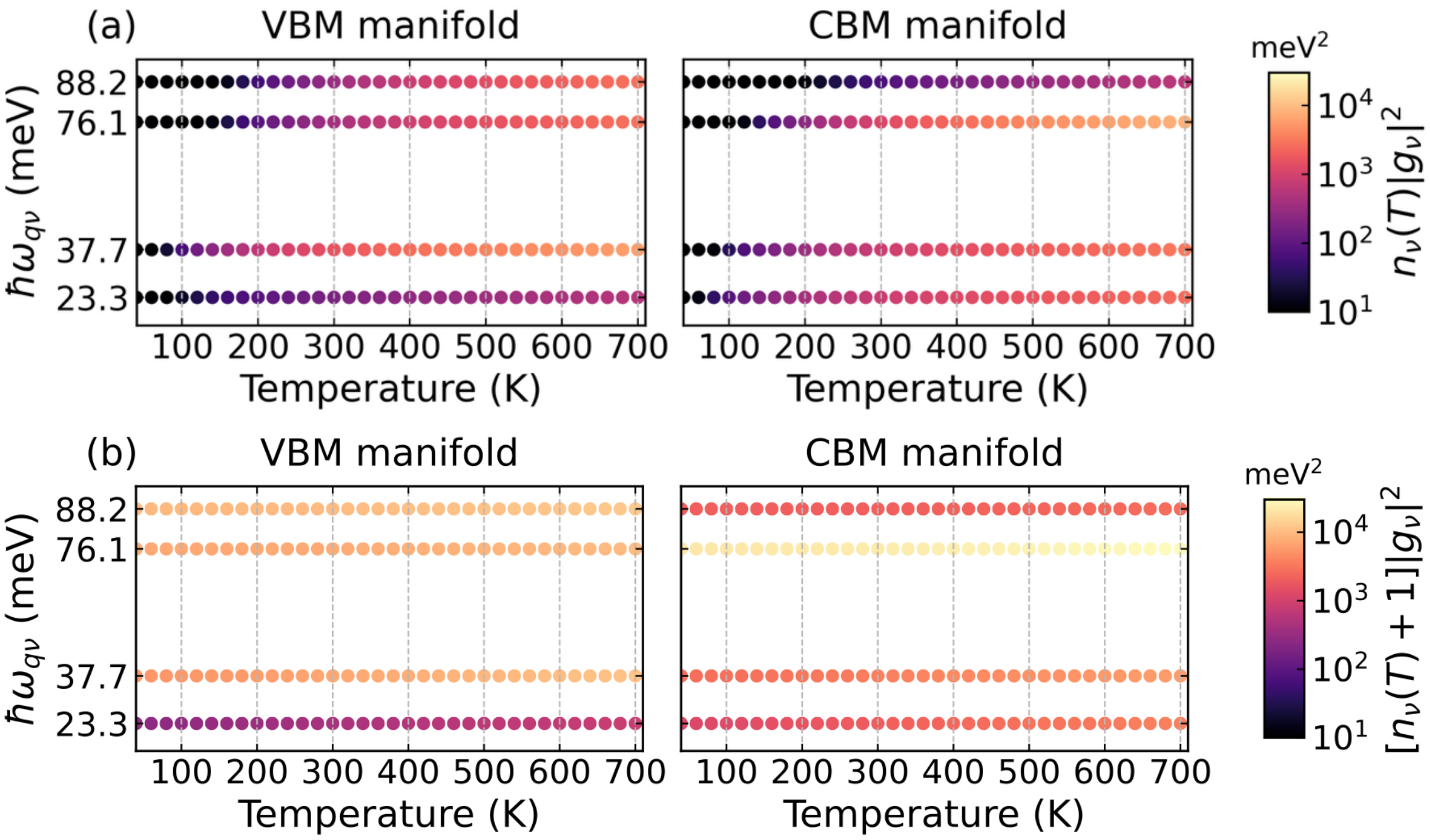

**Figure S5**: Temperature-dependent occupation-weighted electron–phonon coupling evaluated at $\mathbf{k} = \Gamma$ and $\mathbf{q} = 0.85X$ for (a) Phonon absorption, $n_\nu(T)|g_\nu|^2$ and (b) phonon emission $[n_\nu(T) + 1]|g_\nu|^2$, both resolved for the VBM and CBM manifolds. Phonon absorption is strongly suppressed at low temperature, whereas the spontaneous-emission contribution remains finite. With increasing temperature, the phonon-absorption weight grows most strongly for the LA mode in both electronic manifolds and for the TO mode in the CBM manifold.

One issue with boron arsenide is the arsenic desorption at elevated temperatures. During our PL experiments, we found BAs samples to degrade at temperatures near 350 °C. However, when passivated with $Al_2O_3$ desorption is suppressed and can be pushed up to 500 °C with minimal surface degradation. This highlights the necessity of passivation layers for high temperature use of BAs devices. This surface degradation is shown in Figure S6:

25 °C   350 °C   500 °C

Non-passivated BAs during temp dependent PL studies

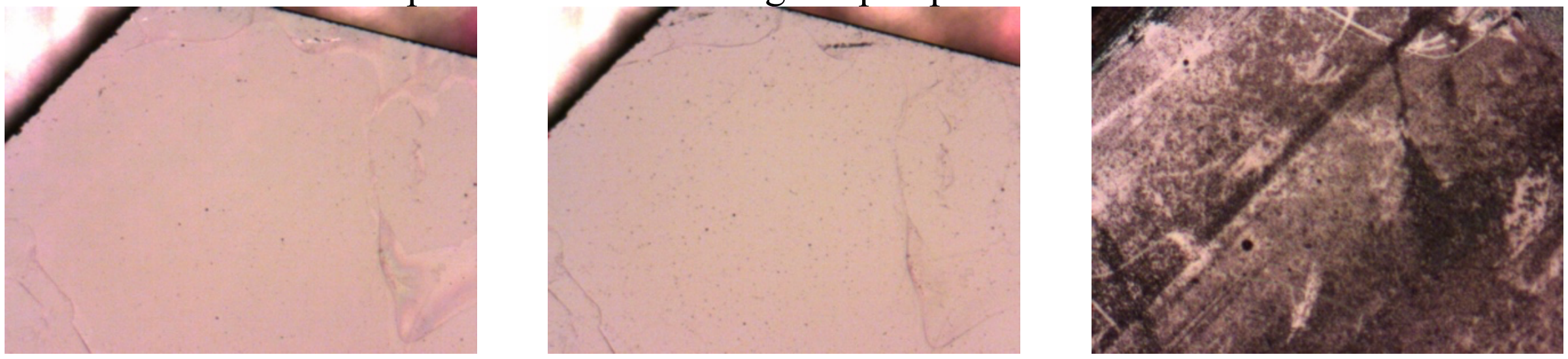

$Al_2O_3$ passivated BAs samples during temp dependent PL studies

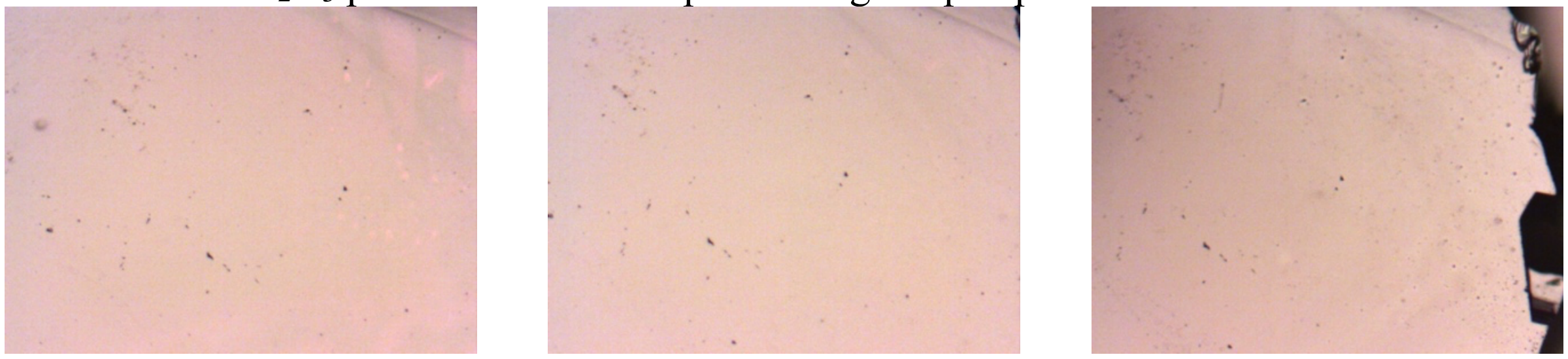

**Figure S6**: Temperature dependent PL studies yield significant surface degradation of BAs samples that were not passivated. ~10nm of $Al_2O_3$ passivation was found to be significant in suppressing surface degradation. Early onset of surface degradation becomes visible at 350°C.